%% file: chapter.tex
\documentclass[graybox, envcountchap]{svmult}

\usepackage{mathptmx}        
\usepackage{amsmath}
\usepackage{amssymb}
\usepackage{color}
\usepackage{helvet}          
\usepackage{courier}         
\usepackage{dirtree}

\usepackage{makeidx}        
\usepackage{graphicx}        
\usepackage{subfig}

\usepackage{multicol}        
\usepackage[bottom]{footmisc}

\usepackage{hyperref}        
\hypersetup{colorlinks=true,urlcolor=blue}

\usepackage[misc]{ifsym}

\makeindex             

\begin{document}


\title{Machine learning prospects in black hole X-ray modelling}
\titlerunning{ML prospects in black hole X-ray modelling} 
\author{Swarnim Shashank, Temurbek Mirzaev and Honghui Liu}
\authorrunning{S. Shashank, T. Mirzaev and H. Liu}
\institute{Swarnim Shashank (\Letter) 
\at Institut f\"ur Astronomie und Astrophysik, Eberhard-Karls Universit\"at T\"ubingen, D-72076 T\"ubingen, Germany
\at College of Fellows, Eberhard-Karls Universit\"at Tübingen, D-72070 T\"ubingen, Germany;
\email{swarnim.shashank@uni-tuebingen.de}
\and 
Temurbek Mirzaev 
\at Center for Astronomy and Astrophysics, Center for Field Theory and Particle Physics and Department of Physics, Fudan University, Shanghai 200438, China
\at Institute for Advanced Studies, New Uzbekistan University, Movarounnahr str. 1, Tashkent 100007, Uzbekistan
\at Ulugh Beg Astronomical Institute, Tashkent 100052, Uzbekistan;
\email{t.mirzayev@newuu.uz}
\and
Honghui Liu 
\at Institut f\"ur Astronomie und Astrophysik, Eberhard-Karls Universit\"at T\"ubingen, D-72076 T\"ubingen, Germany;
\email{honghui.liu@uni-tuebingen.de}
}
%
%
\setcounter{chapter}{15}
\maketitle

\abstract{X-ray spectra of accreting black holes carry information on the spacetime, the geometry of the inner accretion flow and the state of the illuminated gas. However, the physical models used for data analyses are becoming expensive. Some, such as radiative-transfer models, are expensive to compute; others are cheaper to compute but are too large to store as tables or too slow to evaluate as often as a statistical fit requires. This chapter reviews how machine learning methods are being implemented to remove these limits. Physics-informed neural networks and neural operators are discussed as a way to accelerate the radiative transfer calculation of the local reflection spectrum, with the governing equations, rather than a library of precomputed solutions, supplying the training signal. Neural network emulators that replace existing models in spectral fitting are then described for relativistic reverberation, for radiative transfer in accretion disc winds, and for relativistic transfer functions. In each case, training set costs more to produce than the network costs to train, and accuracy depends more on what is learned and how it is represented than on the architecture. The chapter closes with practical guidance on building, validating and deploying emulators for X-ray spectral analysis.}


\section{Introduction}
\label{sec:1}

\begin{figure}[t]
\centering
\includegraphics[width=0.8\textwidth]{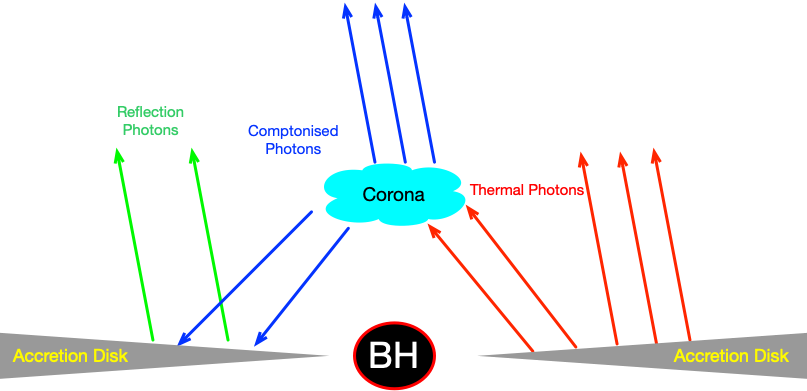}
\caption{The black hole--disc--corona geometry.}
\label{fig:bhdisc}
\end{figure}

Accreting black hole systems are typically strong sources of X-ray radiation, with their spectra generally consisting of a few characteristic components: (1) thermal emission originating from a geometrically thin, optically thick accretion disk \cite{1973A&A....24..337S, 1973blho.conf..343N} (Fig.~\ref{fig:bhdisc} red arrows); (2) non-thermal emission produced by a hot corona (with temperatures of order $\sim$100 keV), exhibiting a power-law–like spectrum that is modified by a high-energy cutoff \cite{1975ApJ...195L.101T, 1976ApJ...204..187S, 1995ApJ...438L..63Z} (Fig.~\ref{fig:bhdisc} blue arrows); and (3) coronal emission that is reprocessed by the accretion disk, commonly known as the reflection component \cite{1995Natur.375..659T, 2013Natur.494..449R, 2021SSRv..217...65B} (Fig.~\ref{fig:bhdisc} green arrows).

The thermal disk and coronal spectra are relatively smooth, featureless continua and are therefore straightforward to model, at least phenomenologically. In contrast, the disk-reflection spectrum contains complex atomic and scattering features, including fluorescent emission lines, absorption edges, and the Compton hump. Calculating the rest-frame reflection spectrum requires solving the ionization and thermal balance together with the radiative-transfer equation over a high-dimensional parameter space: the gas density, elemental abundances, ionization parameter, and the photon index and high-energy cutoff of the illuminating coronal spectrum. The resulting reflection spectrum must then be convolved with a relativistic transfer function that depends on additional parameters, including the black hole spin, disk inclination, inner disk radius, and radial emissivity profile.
The transfer function, or impulse response, $R(E,t)$, is defined as the reflected flux received at energy $E$ and time delay $t$ following a flash of coronal emission. Integrating over delay gives the time-averaged reflection spectrum, which is the quantity modelled in reflection spectroscopy \cite{bambi2017}; taking its Fourier transform at non-zero frequency and cross-correlating energy bands gives the lags measured in reverberation mapping \cite{uttleycasella2014,ingram2019}. The time-averaged spectrum is therefore the zero-frequency component of the cross-spectrum, although the spectrum modelled in reflection spectroscopy also includes the direct continuum. Both techniques constrain the same physical parameters (the geometry, set by black hole spin $a$, coronal height or extent, disc inclination $i$ and inner radius, together with the disc ionisation and density), but through different and partly complementary degeneracies.

Joint fits exploit a specific complementarity between the two observables. The time-averaged spectrum constrains the \emph{shape} of the relativistic smearing but is largely blind to its absolute scale, since the smearing depends on radius in units of $R_{g} = GM/c^{2}$ and a spectrum carries no independent time-scale. The lags carry the missing scale. The lag amplitude is a light-crossing time, it sets the geometry in physical units and therefore constrains the black hole mass as well as the shape of the smearing. Fitting both together breaks degeneracies that neither observable resolves alone
\cite{chainakun2016,ingram2019}.

We are entering an era in astrophysics in which both the volume and quality of observational data are increasing rapidly, placing increasingly stringent demands on the accuracy and computational efficiency of theoretical models. For spectral models of black-hole accretion systems, this trend creates two major challenges for model construction:

\begin{itemize}
\item \textbf{The size of tabulated models.} A common approach to spectral fitting is to precompute model spectra on a grid in parameter space. As data quality improves, finer energy and parameter grids are required to achieve sufficient accuracy. For example, the FITS file containing the tabulated local disk-reflection model \textsc{xillverCp}\footnote{\url{https://www.sternwarte.uni-erlangen.de/~dauser/research/relxill/}} is currently approximately 6 GB in size. A file of this size can already be difficult to distribute, load, and use on a personal laptop. In the future, the improved data quality expected from NewAthena will likely require even larger and more finely sampled model tables \cite{Liu:2024xim}.

\item \textbf{The computational cost of model calculations.} In the case of local disk-reflection models, calculating a single spectrum can take several days on one CPU, while approximately $10^5$ spectra are required to construct a complete FITS table. Such a large computational cost makes it difficult to update these models following new theoretical developments or observational findings.
\end{itemize}

These challenges motivate two promising applications of machine learning to the modeling of emission from black-hole accretion systems: (1) using neural-network emulators to replace the large FITS files used to store precomputed model tables, while retaining sufficient interpolation accuracy; and (2) using machine-learning techniques to accelerate computationally expensive physical calculations, such as radiative-transfer simulations.

\section{Why Emulation Rather Than Interpolation}
\label{sec:whyemulate}

In X-ray astronomy, an expensive model is traditionally replaced by a table model:
the model is precomputed on a parameter grid and interpolated between grid
points \cite{Garcia2013}. Table models work well in a few dimensions but become
expensive as more parameters are added. The number of stored spectra grows as the
product of the number of grid points in each parameter, so a table dense
enough to resolve the iron line's simultaneous dependence on spin, source
height, inclination, ionisation and density becomes impractical to store and even more costly to generate \cite{ricketts2025}. Linear interpolation is also a poor
model of the underlying function: the response of the spectrum to inner radius
or inclination is strongly non-linear, and the non-linearity is worst in the
narrow features that carry the parameter information \cite{ricketts2026}.
Matzeu et al. make the same argument for disc winds, noting that the
interpolation pathologies of multidimensional table models in standard fitting
packages were among their motivations for emulation \cite{matzeu2022}.

A neural network emulator replaces the lookup table with a parametric function
trained on samples of the same expensive model. Three properties make neural network emulation attractive. $(i)$ Feed-forward networks are universal approximators
\cite{hornik1989}, so an arbitrary continuous function on a bounded domain can
be approximated to a specified accuracy by a network of sufficient size.
$(ii)$ A trained network is small: a typical spectral emulator has of order
$10^{6}$ float32 weights and occupies a few megabytes, and an
$8$-million-parameter network about $32\,$MB, far below the storage an
equivalent table would require. $(iii)$ A network is differentiable with
respect to its inputs, which makes Hamiltonian Monte Carlo, variational
inference and simulation-based inference available
\cite{cranmer2020,buchner2023}. None of these methods is practical with a
non-differentiable numerical model.

The same machinery can be applied to the calculation itself rather than to its
output. A physics-informed network represents the unknown radiation field and
is trained by minimising the residual of the transfer equation together with
its boundary terms, with the depth derivatives supplied by automatic
differentiation \cite{Raissi2019,Mishra2021}. The governing equation takes the
place of a training set, so no precomputed solutions are needed. The price is a
loss of generality, because the network solves only the problem on which it was
trained. An operator network takes the complementary approach: it learns the map
from illumination and atmospheric conditions to the radiation field, so that a
single trained model spans a family of solutions \cite{Lu2021,Wang2021}. Neither
approach replaces a table model directly. Both instead replace the solution of
the transfer equation inside the iteration used to build such a table, which
dominates its cost.

The requirements an emulator must meet are set by the model it replaces, and the most
restrictive requirement differs from case to case. Where the original model is fast
enough to evaluate but too large to store, the requirement is compactness;
where it is compact enough but too slow to be called repeatedly by a sampler,
then the requirement is fast evaluation \cite{ricketts2026}. Accuracy is the
requirement common to both. The emulation error must remain below the
dominant systematic uncertainty: the cross-calibration uncertainty of the
instruments for a model fitted to data, or, for an emulator trained on simulated
spectra, the residual noise of the original calculation. Both uncertainties are typically of the order of a few per cent. Meeting these requirements is not sufficient on its own,
because an emulator can satisfy an aggregate error budget and still bias a
posterior. The decisive test is whether fits with the emulator recover the input
parameters.

\input{section_pinn_operators}

\input{section_reverberation}

\input{section_trff}

\input{section_wind}

\section{Summary and Outlook}
\label{sec:summary}

The four cases in this chapter address the same bottleneck in different
ways. Physics-informed and operator networks target the local reflection
calculation itself, where a single converged atmosphere costs tens of hours
and the governing equation, rather than a library of solutions, supplies the
training signal. The other three emulators replace existing models that can be computed
but cannot be evaluated as often as inference requires: the \textsc{rtfast} models
because a reverberation model is called tens of thousands of times in a fit,
the \textsc{relxill\_nk} transfer-function networks because each added
parameter multiplies the size of the table they need, and \textsc{xrade}
because a single Monte Carlo wind simulation takes hours.
Table~\ref{tab:surrogates} summarises their performance.Table~\ref{tab:surrogates} collects what each achieves.

\begin{table}[t]
\caption{The four cases discussed in this chapter. Accuracy is quoted in the terms
each author uses and the figures are not directly comparable.}
\label{tab:surrogates}
\begin{tabular}{p{2.2cm}p{2.4cm}p{3.0cm}p{2.0cm}p{2.4cm}}
\hline\noalign{\smallskip}
Network & Parent & Learned quantity & Size & Accuracy / gain \\
\noalign{\smallskip}\svhline\noalign{\smallskip}
PINN, DeepONet
  & local transfer solve
  & radiation field, or the operator mapping illumination to spectrum
  & --
  & prospective \\
\textsc{rtfast}
  & \textsc{rtdist}
  & full spectrum, PCA to $200$ components
  & $7$-network ensemble
  & $\sim\!3\%$; $200\times$ serial, $8000\times$ batched \\
\textsc{rtfast2}
  & \textsc{reltrans} reflection component
  & spectrum as a function of continuous energy
  & $8\times10^{6}$ weights
  & $85\%$ within $1\%$; $4$--$10\times$ \\
Transfer-function networks
  & \textsc{relxill\_nk} ray tracing
  & $f_{1,2}$, $\cos\theta_{\rm e}$, $g_{\rm min}$, $g_{\rm max}$
  & $5\times10^{5}$ weights, $2\,$MB
  & $0.04\%$ of peak; replaces a $\sim\!40\,$GB table \\
\textsc{xrade}
  & \textsc{mcrt} disc wind
  & spectrum on $1000$ energy bins
  & $2.0\times10^{6}$ weights
  & $\sim\!1.4\%$; $4.9\times10^{-5}\,$s against $10$--$50\,$min \\
\noalign{\smallskip}\hline\noalign{\smallskip}
\end{tabular}
\end{table}

\subsection{Practical Guidance}
\label{sec:guidance}

The emulators above were built for different models and cost structures, with
differing degrees of success.
The recommendations below generalise beyond any one of them, in roughly the
order the decisions arise in practice.

\begin{enumerate}
\item \textbf{Diagnose the cost structure first.} A model costing tenths of a
  second is expensive because inference may call it $10^{6}$ times: the emulator
  must be fast enough to be called by the sampler, and the training set can be
  generated as needed. A model costing hours per evaluation is expensive on a
  single call, so the training set is usually limited to existing simulations,
  which constrains the achievable accuracy more than any architectural choice
  \cite{matzeu2022}. A model fast enough to run but whose tabulated form
  cannot be stored is bound by compactness rather than speed, and the emulator
  is judged against the size of the table it removes.

\item \textbf{Budget for the training set, not for the network.}
  \textsc{rtfast} required $1.1\times10^{7}$ spectra and approximately $700\,$GB,
  \textsc{xrade} inherited a grid that took eight months on $600$ cores, and
  the ray-tracing behind the transfer-function networks amounts to about two
  hundred gigabytes of photon data. Generating the data cost more than fitting
  the network in every case, so a speed comparison should report data
  generation, training and inference separately: quoting only the inference time
  overstates the gain. The cost of the training set also ties the emulator to
  the version of the code that produced it, and the physics is revised more
  often than the emulator is rebuilt. An emulator trained on the governing
  equation rather than on a library of solutions
  (Sect.~\ref{sec:pinn_operators}) does not require a new training library when
  the physics changes, although it must still be retrained.

\item \textbf{Characterise the model, and learn only what cannot be derived.}
  One-dimensional parameter sweeps reveal whether the function is dominated by
  smooth trends, sharp localised features, or both; the answer determines
  whether principal component decomposition, Fourier embeddings, or neither is
  appropriate. A feature that can be derived cheaply should not be learned at
  all \cite{ricketts2026}. Dividing the target by an analytic expression that
  captures its leading behaviour leaves a residual of order unity, which a far
  smaller network can represent: the transfer-function networks of
  Sect.~\ref{sec:relxillnk} reach $0.04\%$ of peak with $5\times10^{5}$
  weights because each target is divided by an analytic or precomputed
  reference before training (for the redshift envelope, the weak-field
  Keplerian limit), not because of the network architecture. The
  physics-informed losses of Sect.~\ref{sec:pinn_operators} apply the same
  principle to the loss function rather than to the target.

\item \textbf{Decompose the model and emulate only the expensive part.} If a
  slow component contributes only a small fraction of the total output, emulating it in
  isolation converts a given fractional error into a proportionally smaller
  error on the observable, while leaving the rest of the physics exact
  \cite{ricketts2026}. As discussed in Sect.~\ref{sec:rev:rtfast2}, the isolated component is
  harder to learn.

\item \textbf{Design the training set and validate.} Where the
  simulator is cheap enough to allow a choice, quasi-random or Latin hypercube
  sampling of the prior volume covers a high-dimensional domain far more
  efficiently than a product grid \cite{mckay2000}. Where a grid must be
  inherited, expect the largest residuals where it samples most sparsely, and
  treat the grid spacing, logarithmic or linear, as a design parameter in
  its own right. A held-out split drawn from the same design tests only
  whether the network has memorised the training points; fresh simulations at
  parameter values \emph{between} design points test whether it has learned the
  function, and it is between design points that interpolation-based
  alternatives fail most visibly \cite{matzeu2022}.

\item \textbf{Match the loss and the output representation to the scientific
  requirement.} If the requirement is a few percent accuracy in
  linear flux, train on fractional error in linear flux rather than on mean
  squared error in log space \cite{ricketts2026}. The output representation is
  part of the same decision and involves a trade-off: predicting log flux
  compresses the dynamic range, while predicting linear flux with a
  positivity-preserving activation guarantees a physically valid spectrum
  \cite{matzeu2022}.

\item \textbf{Do not expect an architecture to transfer.} Claims that
  emulator architectures are model-agnostic are rarely borne out for a specific
  model. The
  \textsc{rtfast} recipe did not transfer even to a component of the
  \emph{same} model \cite{ricketts2026}, and activation functions designed
  elsewhere for spectral emulation \cite{alsing2020} were outperformed by a
  plain rectified linear unit on disc-wind spectra \cite{matzeu2022}.
  Emulators developed in cosmology often benefit from tightly constrained
  parameter priors, which are not available when fitting a heterogeneous
  population of accreting sources.

\item \textbf{Validate on posteriors, not on error budgets.} An emulator that
  satisfies an aggregate error budget can still produce tight, biased
  posteriors. A small residual localised where the parameter information sits
  does more damage than a larger one spread across the continuum, and no
  summary statistic over energy bins distinguishes the two cases: \textsc{xrade}'s
  largest residuals fall at $7$--$8\,$keV, exactly where Fe\,\textsc{xxv} and
  Fe\,\textsc{xxvi} carry the wind parameters. Fit simulated data generated with
  the exact model and check that the input parameters are recovered, and where
  the exact model can be run, compare full posterior contours rather than
  best-fit values \cite{matzeu2022}. Propagating the residual through the
  instrument response identifies \emph{which} parameters are affected,
  something an aggregate error statistic cannot do. Add the emulator error as a
  systematic in the likelihood, and consider hybrid chains in which the
  emulator explores the parameter space and the exact model refines the
  posterior \cite{ricketts2025}.

\item \textbf{Never extrapolate, and make extrapolation hard to do
  accidentally.} Evaluating \textsc{rtfast} at a coronal height four times
  the upper limit of its training range gives fluxes wrong by eleven orders of
  magnitude \cite{ricketts2025}, an error that is at least obvious; the more
  dangerous case is a parameter for which the same excursion returns a spectrum
  that looks plausible but is wrong. Bounds should be enforced in the interface rather than
  documented, because the domain of validity is a property of the training set
  and is invisible in the output.

\item \textbf{Plan for where the model will run.} X-ray spectral fitting
  is performed in packages such as \textsc{xspec}, whose compiled model
  libraries cannot be assumed to directly work with a machine-learning libraries; exporting
  the weights as static arrays compiled into the model library removes the
  external dependency and the need for separate data files
  (Sect.~\ref{sec:relxillnk}). Where evaluation inside the likelihood is not
  the immediate goal, a network can instead generate a finer table for
  existing workflows, which leaves them intact at the cost of reintroducing
  the interpolation step \cite{matzeu2022}.
\end{enumerate}


\begin{acknowledgement}
We thank the editors for their input and patience during the completion of the manuscript. The writing of this manuscript was supported by the International Space Science Institute (ISSI) in Bern, through ISSI International Team project 'Maximizing the Potential of X-ray Polarimetric Data to Understand Accreting BHs’ (ISSI Team project 25-649).
\end{acknowledgement}





\clearpage
\input{references}


\end{document}

%% file: section_pinn_operators.tex
\section{Physics-Informed Neural Networks and Operator Learning}
\label{sec:pinn_operators}

The calculation of an X-ray reflection spectrum contains several nested physical and numerical problems. The radiation field determines the ionisation and thermal state of the illuminated gas, the resulting state determines its opacity and emissivity, and these quantities, together with Compton scattering, determine a new radiation field. The calculation is repeated until a self-consistent solution is obtained. Physics-informed neural networks (PINNs) and neural operators offer two different ways to approximate parts of this procedure. A PINN is normally trained to solve one specified differential or integro-differential problem, whereas an operator network is trained to predict a family of solutions corresponding to different input functions or physical parameters \cite{Lu2021,Raissi2019}.

This section first identifies the relevant learning problems in a conventional non-relativistic reflection calculation. It then describes how a PINN can be formulated for the radiative-transfer equation and how DeepONet can learn mappings between illumination, atmospheric conditions, and radiation fields. The aim is to explain the construction and possible use of these models, with particular attention to their potential to accelerate repeated radiative-transfer calculations.

\subsection{The Learning Problem in Non-Relativistic Reflection}
\label{subsec:reflection_learning_problem}

The non-relativistic reflection calculations determine the
radiation emerging from an illuminated disc atmosphere in its local
rest frame. A common idealisation represents a small portion of the
disc as a plane-parallel, optically thick slab. The radiation field,
temperature, and ionisation structure are coupled: absorption and
scattering modify the illuminating radiation, while the resulting
plasma state determines the opacity and emissivity. Computing the
reflected spectrum therefore requires a self-consistent treatment
of radiative transfer, thermal balance, and ionisation equilibrium.

Established models include the \textsc{reflionx} family,
\textsc{xillver}, and \textsc{titan}, which differ in their atomic
data and numerical treatment of radiation. The calculations
underlying \textsc{reflionx} describe an illuminated constant-density
slab, using a Fokker--Planck/diffusion treatment of the diffuse
radiation and Compton energy exchange, together with escape
probabilities for resonance-line transfer
\cite{RossFabian2005}. In \textsc{xillver}, the Feautrier method
is used to solve the transfer equation, while \textsc{XSTAR} supplies the
atomic physics needed to calculate the plasma state, emissivities,
and opacities \cite{Garcia2013}.

\textsc{titan} provides another approach, solving the coupled
radiation and plasma problem outside local thermodynamic
equilibrium. It employs accelerated Lambda iteration for both
line and continuum transfer and can be coupled to the Monte Carlo
code \textsc{noar} to account for Compton redistribution in the
high-energy continuum \cite{Dumont2003}.

\textsc{DAO} is a recently introduced, open-source code for
calculating non-relativistic X-ray reflection spectra
\cite{Huang2025DAO}. Access to its source code allows
users to inspect and modify the calculation, implement
alternative physical assumptions, and explore the
integration of neural approximations into individual
computational steps. Its support for user-specified
illuminating spectra also makes it a useful setting
for developing operators that learn the atmospheric
response to different incident radiation fields.

For a plane-parallel atmosphere, the angle and
energy-dependent radiative-transfer equation can be
written as

\begin{eqnarray}
    \mu\frac{\partial I(z,\mu,E)}{\partial\tau(E)}
    &=& S(z,\mu,E)-I(z,\mu,E),
    \label{eq:reflection_rte}
\end{eqnarray}
where $I$ is the specific intensity, $E$ is the photon energy, $\mu$ is the direction cosine, and the monochromatic optical depth satisfies
\begin{eqnarray}
    \mathrm{d}\tau(E)&=&-\chi(E)\,\mathrm{d}z,
    \qquad
    \chi(E)=\alpha(E)+\alpha^{\rm c}(E).
    \label{eq:monochromatic_depth}
\end{eqnarray}
Here $\alpha$ is the absorption coefficient and $\alpha^{\rm c}$ is the Compton-scattering coefficient. Sign conventions for $z$, $\tau$, and $\mu$ must be kept consistent when implementing the equation and its boundary conditions.

A principal scalar control variable is the ionisation parameter. In the \textsc{xillver} convention it is
\begin{eqnarray}
    \xi&=&\frac{4\pi F_{\rm X}}{n_{\rm H}},
    \label{eq:ionization_parameter}
\end{eqnarray}
where $F_{\rm X}$ is the incident X-ray flux integrated over the model's specified energy band and $n_{\rm H}$ is the hydrogen number density \cite{Huang2025DAO}. Because reflection codes have not always used identical integration bands or density conventions, a neural training set must store the precise definition used to generate each model.

The Feautrier variables combine two oppositely directed rays,
\begin{eqnarray}
    u(z,\mu,E)&=&\frac{1}{2}\left[I(z,+\mu,E)+I(z,-\mu,E)\right],
    \label{eq:feautrier_u}\\
    h(z,\mu,E)&=&\frac{1}{2}\left[I(z,+\mu,E)-I(z,-\mu,E)\right].
    \label{eq:feautrier_h}
\end{eqnarray}
Under the forward--backward symmetry assumed for the
source function in the Feautrier formulation used by
\textsc{xillver} \cite{Garcia2013}, the transfer equation
becomes
\begin{eqnarray}
    \mu^{2}\frac{\partial^{2}u(\mu,E)}{\partial\tau^{2}(E)}
    &=&u(\mu,E)-S(E).
    \label{eq:feautrier_rte}
\end{eqnarray}
The conventional method discretises this equation in depth and solves the resulting block-tridiagonal system by forward elimination and back substitution. The top boundary supplies the incident coronal radiation, while the bottom boundary may contain thermal disc radiation. For comparisons in which bottom illumination is neglected, that incoming boundary intensity is set to zero \cite{Garcia2013,Huang2025DAO}.

The source function couples the transfer equation to atomic emission, absorption, and Compton scattering. Schematically, it can be written as
\begin{eqnarray}
    S(E)&=&\frac{j(E)}{\alpha(E)+\alpha^{\rm c}(E)}
    +\frac{\alpha^{\rm c}(E)}{\alpha(E)+\alpha^{\rm c}(E)}J^{\rm c}(E),
    \label{eq:reflection_source}
\end{eqnarray}
where $j$ contains thermal, line, and recombination emissivities. The Comptonised mean intensity $J^{\rm c}$ is obtained by integrating the radiation field against an energy-redistribution kernel. Therefore, even when the plasma state is held fixed, the source depends on the radiation field and the transfer equation must be iterated.

\begin{figure}[tbp]
    \centering
    \includegraphics[width=\linewidth]{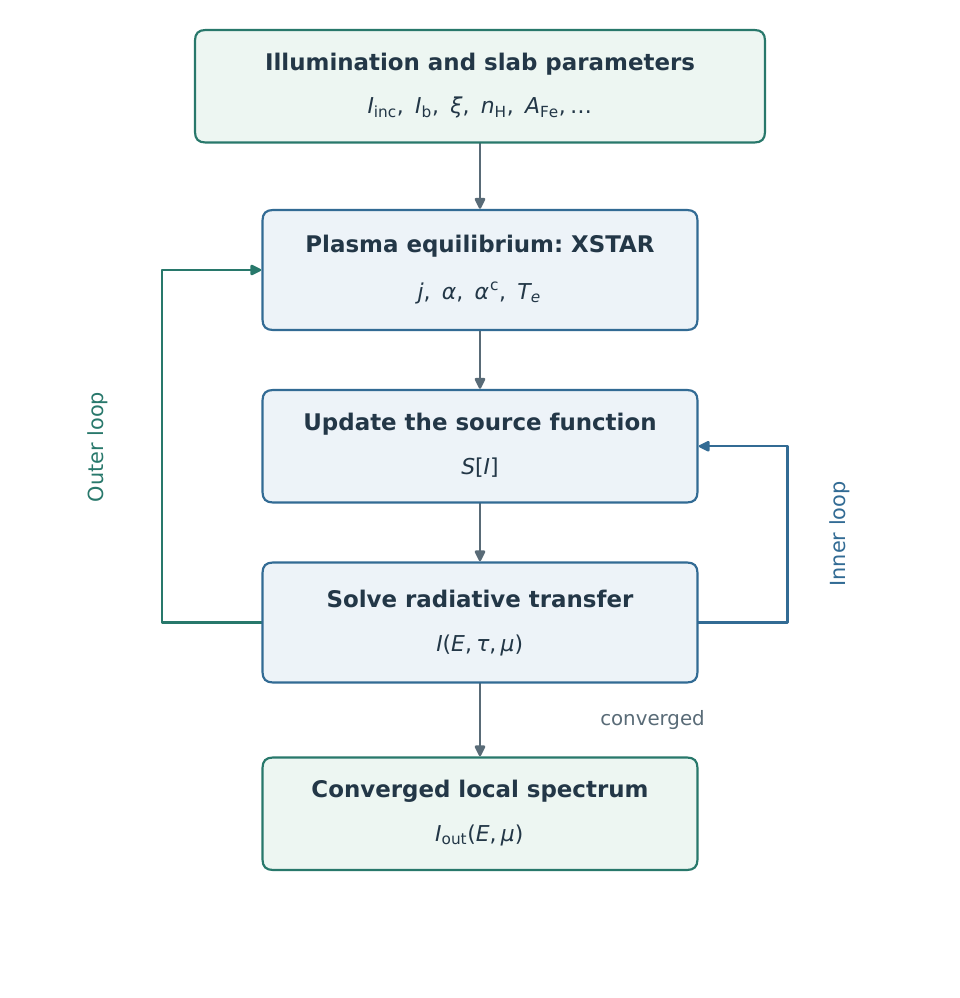}
    \caption{Iterative procedure for calculating
a local non-relativistic X-ray reflection spectrum.
Radiative transfer and thermal and ionisation equilibrium
are solved self-consistently, with the opacities and
emissivities updated between iterations. The converged
solution determines the emergent spectrum.}
    \label{fig:reflection_neural_workflow}
\end{figure}

Figure~\ref{fig:reflection_neural_workflow} summarises the iterative
procedure for calculating a local reflection spectrum.
For a specified incident radiation field and atmospheric
parameters, the radiative-transfer calculation is coupled
to the determination of thermal and ionisation equilibrium.
The resulting temperature and ion populations determine
the opacities and emissivities, which enter the next
transfer calculation. This procedure is repeated until
the radiation field and atmospheric state converge,
after which the emergent reflection spectrum is obtained.

The computational cost arises from resolving the radiation field
in depth, photon energy, and propagation angle while repeatedly
updating the plasma state. Scattering couples different photon
energies, and changes in temperature and ion populations modify
the transfer coefficients. Consequently, an atmosphere calculation
requires repeated transfer and equilibrium solutions.

The \textsc{xillver} calculations presented by
Garc\'ia et al.\ in 2013 illustrate the numerical scale
of the problem. Each atmosphere was discretised using
200 depth zones, 5000 energy points, and 10 angular bins.
The published library contained 720 reflection spectra
sampling the illuminating photon index, ionisation
parameter, and iron abundance \cite{Garcia2013}.
These values characterise that particular set of
calculations. In subsequent work on high-density
reflection, Ding et al.\ investigated increasing the
depth resolution from 200 to 1000 layers to improve
the convergence of the radiative-transfer solution
\cite{Ding2024}.

Constructing reflection libraries requires repeated
solutions of the coupled transfer and plasma-equilibrium
problem. Broader parameter coverage and finer numerical
resolution therefore increase the computational demands,
whereas evaluating an existing spectral table relies
on interpolation. Neural approximations could support
this workflow by accelerating selected computational
steps or learning reusable mappings across a specified
range of physical conditions.

This computational structure motivates several possible uses
of neural approximations. A learned transfer solver could be
inserted into an atmosphere iteration, whereas a neural operator
could approximate the mapping from illumination and atmospheric
inputs to the radiation field or emergent spectrum. These choices
target different parts of the calculation. 

For a reusable neural operator, generating training examples
and optimising the network constitute an initial investment
that may be shared across many subsequent evaluations.
The training domain should therefore be chosen around a
well-defined application, with independent atmosphere solutions
reserved for validation. For spectral emulation, comparison
with interpolation of existing tables is also necessary to
establish the practical benefit.

\subsection{PINNs for Radiative Transfer}
\label{subsec:pinn_transfer}

A PINN represents the unknown radiation field by a
differentiable neural network, whose parameters are
optimised by minimising a loss containing the governing
equation residual and boundary-condition errors
\cite{Raissi2019}. Applications to radiative transfer
have demonstrated this approach for both forward and
inverse problems, with numerical experiments and
error estimates presented by Mishra and Molinaro
\cite{Mishra2021}.

Two formulations are possible. A first-order formulation
predicts $I(E,\tau,\mu)$ and enforces
Eq.~\ref{eq:reflection_rte}. A Feautrier formulation
predicts $u(E,\tau,\mu)$ and enforces
Eq.~\ref{eq:feautrier_rte}. The first-order form retains
the two propagation directions explicitly. The Feautrier
form instead requires second-order depth derivatives
and inherits the assumptions used to obtain the
symmetric source function.

For example, a network for the first-order equation can be written as
\begin{eqnarray}
    I_{\theta}(E,\tau,\mu)
    &=& I_{*}\,N_{\theta}
    \left(\ln\frac{E}{E_{*}},\widetilde{\tau},\mu\right),
    \label{eq:pinn_intensity}
\end{eqnarray}
where $\theta$ contains the trainable parameters, $I_{*}$ and $E_{*}$ are reference scales, and $\widetilde{\tau}$ is a normalised depth coordinate. If the common Thomson-depth coordinate $\tau_{\rm T}$ is used in place of the energy-dependent optical depth, the derivative in Eq.~\ref{eq:reflection_rte} must be transformed using Eq.~\ref{eq:monochromatic_depth}. This chain-rule factor cannot be omitted because the opacity changes with both energy and depth.

Automatic differentiation supplies the depth derivative of the network. The Compton contribution is evaluated by angular and energy quadrature using network predictions at the coupled coordinates. With the plasma state fixed during one transfer solve, the residual is
\begin{eqnarray}
    r_{\theta}(E,\tau,\mu)
    &=&\mu\frac{\partial I_{\theta}}{\partial\tau}
       -S[I_{\theta}](E,\tau,\mu)+I_{\theta}(E,\tau,\mu).
    \label{eq:pinn_residual}
\end{eqnarray}
The notation $S[I_{\theta}]$ emphasises that the scattering part of the source function depends on the predicted intensity. Atomic emissivity, absorption, electron temperature, and scattering coefficients are supplied by the current plasma calculation.

The physical boundary conditions apply only to rays entering the slab. Let $\Gamma_{\rm in}^{\rm top}$ and $\Gamma_{\rm in}^{\rm bottom}$ denote the incoming phase-space boundaries at the top and bottom surfaces. A practical loss function is
\begin{eqnarray}
    \mathcal{L}_{\rm PINN}
    &=&\lambda_{\rm R}
       \left\langle|\widetilde r_{\theta}|^{2}\right\rangle_{\Omega}
       +\lambda_{\rm top}
       \left\langle|\widetilde I_{\theta}-\widetilde I_{\rm inc}|^{2}
       \right\rangle_{\Gamma_{\rm in}^{\rm top}}
       \nonumber\\
    &&+\lambda_{\rm bottom}
       \left\langle|\widetilde I_{\theta}-\widetilde I_{\rm b}|^{2}
       \right\rangle_{\Gamma_{\rm in}^{\rm bottom}}
       +\lambda_{\rm D}\mathcal{L}_{\rm data}.
    \label{eq:pinn_loss}
\end{eqnarray}
Here $\Omega$ is the interior energy--depth--angle domain, the tildes denote dimensionless quantities, and $\mathcal{L}_{\rm data}$ is an optional loss on reference solutions. The weights control the relative contributions of the
transfer residual, boundary conditions, and optional
reference data. Even after nondimensionalisation, these
terms can produce gradients of substantially different
magnitudes, making their balance important for successful
optimisation. Adaptive weighting based on gradient
statistics is one possible strategy for addressing
this difficulty \cite{Wang2021Gradient}. Hard enforcement of a boundary condition through the network ansatz can remove the corresponding penalty term when a suitable construction is available.

\begin{figure}[tbp]
    \centering
    \includegraphics[width=\linewidth]{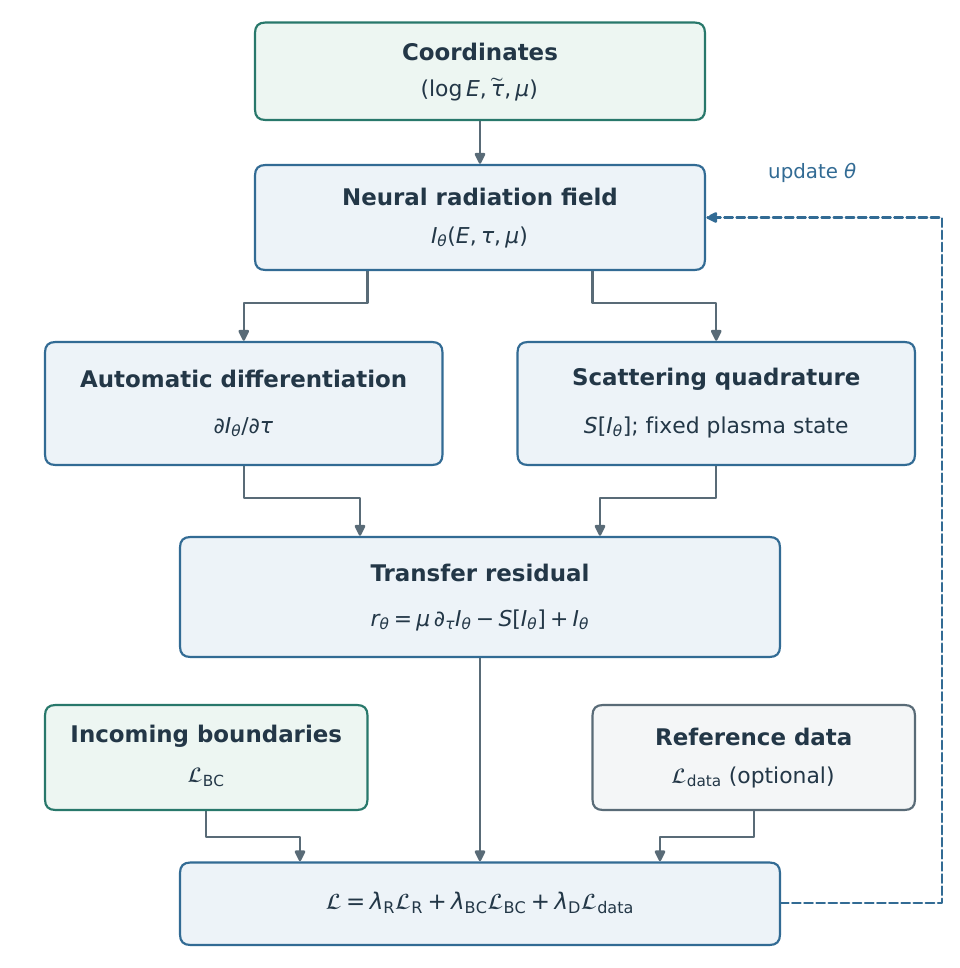}
    \caption{PINN construction for the radiative-transfer step of a reflection calculation. The network predicts a continuous radiation field. Automatic differentiation supplies the transport derivative, while numerical quadrature evaluates the scattering term. The plasma coefficients remain fixed during one transfer solve and are updated by the outer atmosphere iteration.}
    \label{fig:pinn_reflection}
\end{figure}

Figure~\ref{fig:pinn_reflection} illustrates the proposed
construction for the transfer step of a reflection
calculation. The network takes photon energy, depth,
and propagation angle as inputs and predicts the
specific intensity. Automatic differentiation evaluates
the transport derivative, while numerical quadrature
accounts for the scattering contribution. These
quantities enter the transfer residual, which is
minimised together with the errors in the prescribed
incoming radiation at the slab boundaries.

The most direct use in reflection modelling is a hybrid algorithm. \textsc{XSTAR} or another atomic solver supplies the plasma state, the PINN replaces the conventional transfer solution for that fixed state; the new radiation field is returned to the atomic solver, and the outer iteration continues. This approach preserves the detailed atomic database and heating--cooling calculation. A monolithic PINN that also solves thermal and ionisation equilibrium would require differentiable representations of a very large atomic-rate system and is a substantially harder problem.

Training should begin with absorption-dominated cases and gradually introduce stronger scattering, broader energy coverage, and sharper opacity structure. Collocation points should be concentrated near the illuminated surface, spectral edges, strong lines, and regions with rapid thermal transitions. Curriculum strategies can help when the full residual is difficult to optimise \cite{Krishnapriyan2021}. Positivity can be encouraged with a positive output transformation, but the transformation and intensity scaling must retain adequate resolution in both strong and weak spectral features.

Validation requires an independently converged transfer calculation. Useful tests include the error in the internal intensity, the emerging intensity at each viewing angle, the outgoing spectral flux, satisfaction of both incoming boundary conditions, and the residual evaluated on points excluded from training. A small residual on the training points is insufficient because PINNs can converge to inaccurate solutions or fail to resolve localised features \cite{Krishnapriyan2021}.

\subsection{Learning Radiative-Transfer Operators with DeepONets}
\label{subsec:deeponet_reflection}

A conventional PINN is optimised for one specified set of coefficients and boundary conditions. Reflection grids, spectral fitting, and parameter studies require solutions for many illuminations and plasma conditions. Operator learning addresses this repeated-solution problem by approximating a mapping between functions \cite{Lu2021}. In DeepONet, a branch network encodes the input function sampled at a set of sensors, while a trunk network encodes the coordinates at which the output is requested.

There are two useful operator targets. The first is the \emph{transfer-step operator}. It acts within the outer atmosphere iteration:
\begin{eqnarray}
    \mathcal{G}_{\rm tr}:\quad
    \left\{I_{\rm inc},I_{\rm b},j,\alpha,\alpha^{\rm c},T_{e}\right\}
    &\longmapsto&I(E,\tau,\mu).
    \label{eq:transfer_operator}
\end{eqnarray}
All quantities on the left are supplied for the current atmospheric state, the electron temperature $T_e$ determines the thermal redistribution kernel. This target replaces repeated solutions of the transfer equation while retaining the external atomic solver and the outer iteration.

The second target is the \emph{complete local-reflection operator}:
\begin{eqnarray}
    \mathcal{G}_{\rm refl}:\quad
    \left\{I_{\rm inc}(E),\log\xi,\log n_{\rm H},A_{\rm Fe},
    \mu_{\rm inc},I_{\rm b}(E),\ldots\right\}
    &\longmapsto&I_{\rm out}(E,\mu).
    \label{eq:reflection_operator}
\end{eqnarray}
Here the incident spectrum and possible bottom illumination are function-valued inputs, whereas the ionisation parameter, density, abundance, and incidence angle are scalar inputs. The ellipsis denotes other physical parameters included in the chosen reflection model. This operator bypasses the complete nested calculation during inference, but it requires training examples that already contain converged solutions throughout the intended domain.

Let $\boldsymbol{v}$ contain samples of the input functions together with standardised scalar parameters. For an output coordinate $\boldsymbol{y}=(\log E,\mu)$, or $\boldsymbol{y}=(\log E,\widetilde\tau,\mu)$ when the internal field is predicted, a DeepONet takes the form
\begin{eqnarray}
    \widehat{\mathcal{G}}_{\theta}[\boldsymbol{v}](\boldsymbol{y})
    &=&\sum_{k=1}^{p}b_{k}(\boldsymbol{v})\,
       t_{k}(\boldsymbol{y})+b_{0},
    \label{eq:deeponet}
\end{eqnarray}
where $b_k$ and $t_k$ are the outputs of the branch and trunk networks. Multiple physical profiles can be concatenated at their sensor values, encoded separately and merged, or handled by a multi-input operator architecture. The sensor resolution is part of the model definition: variations between sensors cannot be recovered unless they are constrained through other inputs or physics.

The following workflow provides a practical route to training such a model.
\begin{enumerate}
    \item Define the operator and its domain. Specify which physical parameters vary, the allowed illumination functions, whether bottom illumination is included, and whether the output is the internal field or only the emerging spectrum.
    \item Generate converged reference calculations. Sample the physical domain deliberately, with additional coverage near transitions in ionisation or temperature. Record convergence diagnostics and discard failed atmosphere solutions only after identifying why they failed.
    \item Choose the representation. Use logarithmic energy coordinates and scale intensities over their large dynamic range. Retain sufficient spectral resolution around absorption edges, emission lines, and the Compton hump. Store the angle convention and units with the data.
    \item Split the data by complete physical models. Holding out energy bins from spectra already present in training tests coordinate interpolation, it does not test prediction for a new atmosphere or illumination. Separate parameter values or entire incident spectra must be reserved for validation and testing.
    \item Train and validate. A supervised loss compares the predicted and reference intensities. Additional terms may constrain boundary conditions, positivity, energy balance, or the transfer residual. Physics-informed DeepONets can impose differential-equation residuals across a family of inputs \cite{Wang2021}, predicting only the emerging spectrum, however, does not provide the internal radiation field required to evaluate the transfer residual.
\end{enumerate}

The output loss should reflect the intended scientific use.
A global mean-square error can be dominated by bright,
smooth parts of the spectrum while underweighting
diagnostically important features. Validation should
therefore examine both the overall spectral shape and
individual features, including line fluxes and equivalent
widths, absorption edges, the Fe K region, and the Compton
hump. For angle-dependent predictions, the emergent
intensity at individual viewing angles and the
angle-integrated outgoing flux provide complementary
tests.

These quantities should be evaluated for complete physical
models withheld from training, including cases near the
boundaries of the training domain. Tests involving unseen
illuminating spectra are particularly useful for assessing
whether the operator has learned the response to changes
in the input function. Predictions outside the training
domain require separate extrapolation tests.

\begin{figure}[!t]
    \centering
    \includegraphics[width=\linewidth]{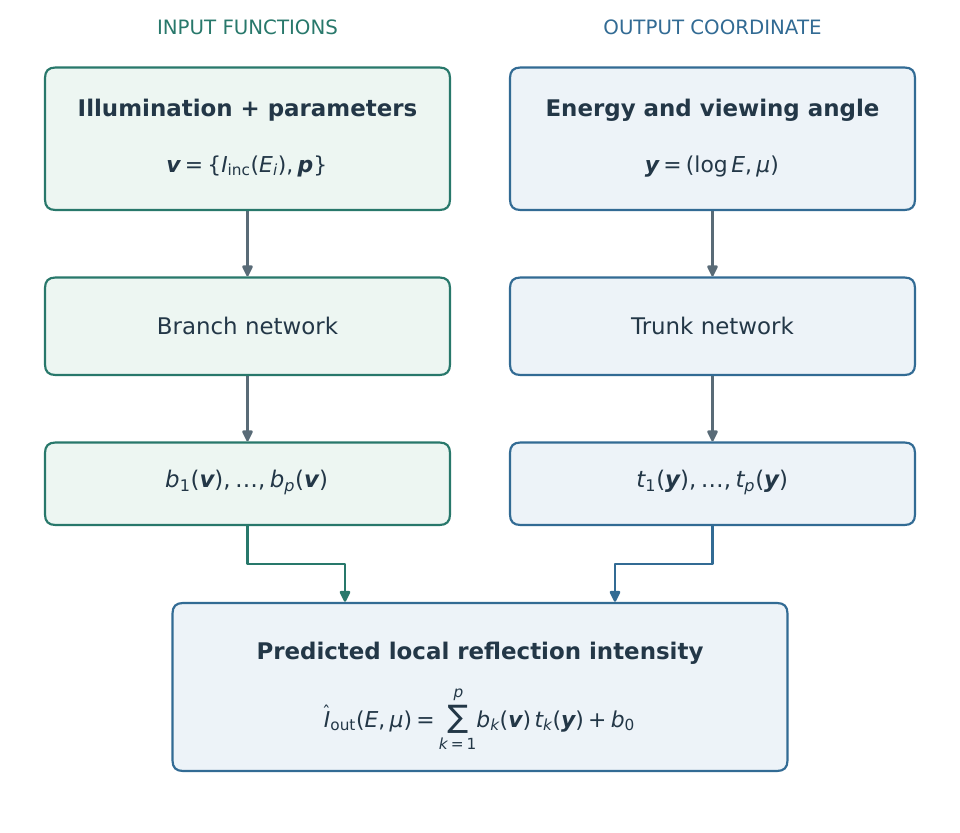}
    \caption{DeepONet formulation for repeated local-reflection calculations. The branch network encodes function-valued illumination and physical parameters; the trunk network encodes the requested output coordinates. A transfer-step operator predicts the internal field for a supplied plasma state, while a complete reflection operator predicts the converged emerging spectrum.}
    \label{fig:deeponet_reflection}
\end{figure}

\begin{table}[tbp]
\caption{Possible neural targets in non-relativistic reflection modelling.}
\label{tab:neural_targets}
\begin{tabular}{p{1.9cm}p{2.8cm}p{2.4cm}p{2.6cm}}
\hline\noalign{\smallskip}
{\raggedright Target\par} & {\raggedright Inputs\par} & {\raggedright Output\par} & {\raggedright Principal use\par} \\
\noalign{\smallskip}\svhline\noalign{\smallskip}
{\raggedright Single PINN solve\par} & {\raggedright One plasma state, boundaries, and scattering kernel\par} & {\raggedright Internal intensity\par} & {\raggedright Solve one transfer problem\par} \\
{\raggedright Transfer operator\par} & {\raggedright Families of emissivity, opacity, temperature, and boundaries\par} & {\raggedright Internal intensity\par} & {\raggedright Accelerate inner transfer solves\par} \\
{\raggedright Reflection operator\par} & {\raggedright Incident spectrum and reflection parameters\par} & {\raggedright Emerging angle-dependent spectrum\par} & {\raggedright Generate grids and repeated model evaluations\par} \\
{\raggedright Physics-informed operator\par} & {\raggedright Function inputs, parameters, and governing equations\par} & {\raggedright Internal intensity or surface spectrum\par} & {\raggedright Combine repeated prediction with physical constraints\par} \\
\noalign{\smallskip}\hline\noalign{\smallskip}
\end{tabular}
\end{table}

Figure~\ref{fig:deeponet_reflection} illustrates how the
branch and trunk networks combine the physical inputs
with the requested output coordinates. The choice of
inputs and training targets determines whether the
network approximates an individual transfer step or
the complete local-reflection calculation. Table~\ref{tab:neural_targets} summarises the learning
formulations and their possible roles in the calculation.
Physics-informed training can be applied to either
operator target, although evaluating the interior
transfer residual requires a representation of the
internal radiation field.

A central motivation for operator learning is the
possibility of representing the response to an entire
incident spectrum, allowing variations in its shape
beyond a small set of prescribed spectral parameters
\cite{Lu2021}. Within a suitably sampled training domain,
this approach could accommodate changes in spectral
curvature, cutoff structure, or additional illumination
components without constructing a separate model for
each analytic family.

Once trained, the operator could support repeated
spectral evaluations, the construction of reflection
grids, and exploration of the dependence on atmospheric
parameters. A differentiable implementation also provides
derivatives of the predicted spectrum with respect to
continuous inputs, which could be useful for sensitivity
analysis and parameter inference. Such applications
require validation of the relevant predictions and,
where used, their derivatives. Published neural transport models, including the attention-based DeepRTE architecture, show how attenuation, scattering, and boundary structure can be incorporated into an operator network \cite{Zhu2026}.

These benefits depend on a demanding validation standard. Sharp atomic features, large intensity ranges, thermal-instability transitions, and multiple-scattering couplings make reflection spectra difficult to interpolate. Training-data generation may dominate the project cost, especially for the complete operator in Eq.~\ref{eq:reflection_operator}. Any speed comparison should report reference-data generation, network training, and inference separately. Comparisons with a conventional solver should use equivalent physical assumptions and comparable accuracy. A neural approximation that reproduces the local spectrum must still be combined with relativistic propagation before it can be used as a complete observed reflection model.

%% file: section_reverberation.tex
\section{Emulating X-ray Reverberation Models}
\label{sec:reverberation}

The previous section dealt with the local reflection spectrum, the rest-frame
emission from an illuminated atmosphere. The spectrum received by an observer is this
local spectrum after relativistic propagation from the disc to the detector, and
the models that perform the propagation are expensive for a different reason:
no single evaluation is slow, but a fit requires tens of thousands of
evaluations.
This section and the next describe emulators for the propagation stage of the
calculation,
beginning with reverberation, where the propagation is resolved in time as
well as in energy.

\subsection{The \textsc{reltrans} Model Family}
\label{sec:rev:reltrans}

\textsc{reltrans} is a state-of-the-art reverberation model for fitting black
hole lag spectra \cite{ingram2019,mastroserio2021}. It assumes a lamppost
point source at height $h$ above a black hole of spin $a$, illuminating a thin
disc viewed at inclination $i$, and computes the relativistic transfer
function by ray-tracing photon geodesics from the corona to the disc and from
the disc to the observer. The coronal spectrum is modelled with
\textsc{nthcomp} \cite{zdziarski1996,zycki1999}, with a photon index allowed
to pivot in time \cite{kotov2001}. The \textsc{rtdist} flavour computes the
disc ionisation self-consistently from the source distance, so that the
observed flux normalisation carries cosmological information and the Hubble
constant becomes in principle measurable from X-ray spectral timing alone
\cite{ingram2022}. Vertically extended coronal geometries have been explored
separately \cite{wilkins2016,chainakun2016,caballero2018,lucchini2023}; they
add parameters and cost, and are the natural next target for emulation.

The family is mass-scale agnostic and has been applied across the mass scale, to
lags traced through the hard state of stellar-mass systems and
across state transitions \cite{uttley2011,demarco2015,kara2019} and to
Fourier-resolved lag--energy spectra of AGN. This breadth is the main difficulty for
an emulator, because the union of the two regimes spans disc densities of
several orders of magnitude, ionisation states from neutral to fully stripped,
and coronal geometries from compact to extended. A single evaluation of the
time-averaged spectrum takes a few tenths of a second on one core, roughly
$0.4\,$s for \textsc{reltrans} and $0.32\,$s for \textsc{rtdist}. The cost is
dominated by the ray-tracing and by the convolution of the relativistic kernel
with the rest-frame reflection spectrum \cite{ricketts2025,ricketts2026}.

\subsection{Designing the Training Set}
\label{sec:rev:data}

The training set costs more to produce than the network costs to fit, and it
sets a ceiling on the accuracy the network can reach. Both emulators bound the
domain with astrophysical knowledge before sampling it, though they do not
draw the same bounds. \textsc{rtfast} is trained for AGN only, with physically
motivated constraints linking coronal flux, distance and ionisation
\cite{ricketts2025}. \textsc{rtfast2} sets its own ranges and excludes the
region of parameter space with $\Gamma > 2.75$, $\log\xi > 4$ and
$\log N_{e} > 17$, where the
underlying \textsc{xillver} calculation no longer produces iron lines
\cite{ricketts2026}. Within the retained volume, parameter vectors are drawn
by Latin hypercube sampling \cite{mckay2000}, logarithmically for parameters
spanning decades and linearly otherwise. Redshift, Galactic absorption and
normalisation enter through cheap analytic prescriptions, so they are held
fixed during training and applied exactly at evaluation time.

The volumes are large: $1.1\times10^{7}$ spectra on the \emph{XMM-Newton} pn
grid, about $700\,$GB, for \textsc{rtfast} \cite{ricketts2025}, and
$1.5\times10^{6}$ spectra between $0.1$ and $100\,$keV for \textsc{rtfast2}
\cite{ricketts2026}. Generating the data cost more than training the network
in both cases, as it does for most surrogates of expensive simulators, so the
scaling of accuracy with training-set size should be measured directly.
For \textsc{rtfast2} the test loss halved for each tenfold increase in the
number of training spectra \cite{ricketts2026}. A cheap diagnostic is to plot the
spectrum against one parameter at a time, which shows where the function is
sharp and where it is smooth, and therefore what the architecture has to
accommodate \cite{wilkinsfabian2012,ricketts2026}.

\subsection{End-to-End Emulation: \textsc{rtfast}}
\label{sec:rev:rtfast}

Both emulators described here target the time-averaged spectrum, which is the
zero-frequency component of the cross-spectrum rather than the lags
themselves. The time-averaged spectrum is the expensive part, since it contains
the ray-traced kernel and its convolution with the rest-frame reflection
spectrum, but an emulator of the frequency-resolved lag--energy spectra is a
further step that neither emulator attempts.

\textsc{rtfast} \cite{ricketts2025} takes the takes the direct approach of learning a map
from the parameter vector $\theta$ to the full model spectrum, which is then
used in place of \textsc{rtdist}. The obstacle is the output dimension. A network
predicting $2017$ energy bins directly must be large, and its loss is
dominated by the continuum bins, which far outnumber the bins containing the
iron line; the network then learns the continuum well and the lines poorly,
whereas the lines carry the parameter information. \textsc{rtfast} addresses this
with principal component analysis, following the precedent set in stellar
population synthesis emulation \cite{alsing2020}. Retaining $K = 200$
components holds the reconstruction error below $0.1\%$, an order of magnitude
below the accuracy demanded of the network itself. The first two components capture
$99.7\%$ of the variance and correspond to a normalisation and a power law;
the remaining $198$ carry the soft excess and the iron line. The network consists of
twelve fully connected layers of $256$ nodes with GELU activations
\cite{hendrycks2016}, trained with a loss that weights each component by the
logarithm of its variance ratio, so that the informative components are not
swamped by the dominant ones.

\begin{figure}[t]
\centering
\includegraphics[width=0.8\textwidth]{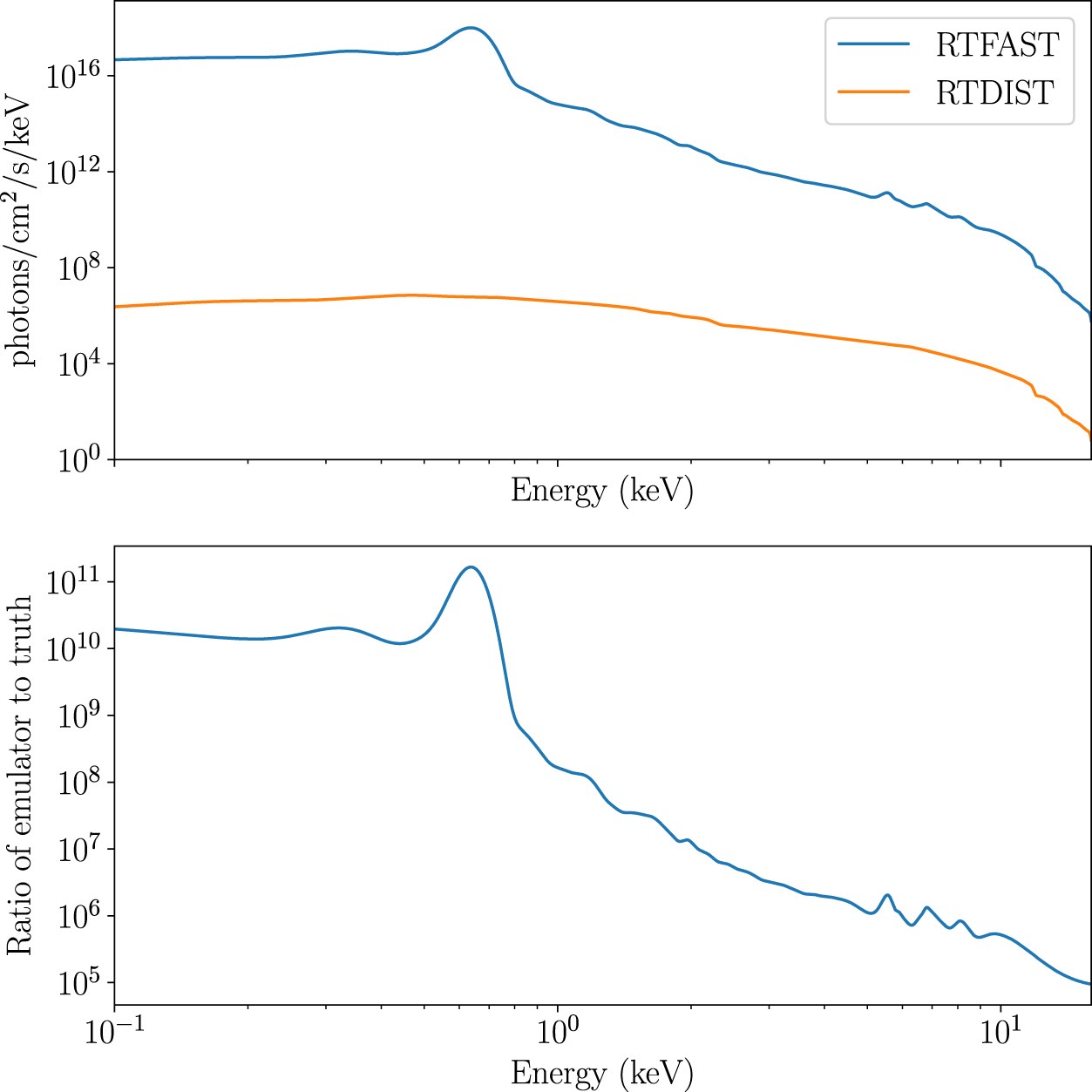}
\caption{\textsc{rtfast} evaluated outside its training range, at a coronal
height of $400\,R_{g}$ against a training range of $1.5$--$100\,R_{g}$. Top:
the emulated spectrum (blue) against \textsc{rtdist} (orange). Bottom: the
ratio of the two, which reaches $\sim\!10^{11}$ at the softest energies.
Adapted from MNRAS 538, 1096–1117 (2025) \cite{ricketts2025}.}
\label{fig:rtfast-extrap}
\end{figure}

Ricketts et al.\ found that a single trained network overestimated the spectrum by about $3\%$ on average.
Averaging seven independently trained networks removed that offset and placed
approximately $56\%$ more of the residuals within $\pm 1\%$, at $2.7$ times
the cost of one network rather than seven times \cite{ricketts2025}.
\textsc{rtfast} evaluates in $1.62\times 10^{-3}\,$s, compared with $0.32\,$s
for \textsc{rtdist}, a factor of $200$ in strictly serial comparison and $8000$
in batch evaluation, which reduces the time for a full posterior fit from
months to hours. Three
limitations motivated the redesign that led to \textsc{rtfast2}. $(i)$ The accuracy
plateaued at about $3\%$, which is only marginally adequate compared with the
\emph{XMM-Newton} systematics.
$(ii)$ Fits to simulated data returned posteriors that were tight but
displaced from the input values by a few per cent, which for a model of this
statistical precision means a posterior that excludes the true parameters.
$(iii)$ Training on a fixed instrumental grid tied the emulator to
\emph{XMM-Newton} between $0.1$ and $20\,$keV. A further lesson applies to all
emulators: evaluating \textsc{rtfast} at a coronal height of $400\,R_{g}$,
outside its training range of $1.5$--$100\,R_{g}$, produces fluxes wrong by
orders of magnitude (Fig.~\ref{fig:rtfast-extrap}), and for other parameters
the failure is less obvious and therefore more dangerous \cite{ricketts2025}.

\subsection{Modular, Resolution-Independent Emulation: \textsc{rtfast2}}
\label{sec:rev:rtfast2}

The successor emulator, \textsc{rtfast2} \cite{ricketts2026}, changes what is
learned rather than the network architecture. The observed \textsc{reltrans} spectrum is the sum of a cheap
analytic Comptonised continuum and a relativistically convolved reflection
component, and the reflection component carries essentially all of the cost
while contributing only $1$--$10\%$ of the flux. Emulating it alone, at fixed
\emph{fractional} accuracy, therefore gives an order-of-magnitude smaller
error on the total spectrum and removes several parameters from the learning
problem. The cost is that the isolated component is harder to learn, because
the smooth continuum no longer masks its structure.

The second change is that the spectrum is no longer treated as a fixed-length vector.
Rather than learning $\hat{\mathbf{y}}(\theta) \in \mathbb{R}^{M}$ on a grid
of $M$ bins, \textsc{rtfast2} learns the spectrum as a function of a
continuous energy coordinate conditioned on the parameters,
\begin{equation}
\hat{\ell}(x;\theta) \approx \ell(x;\theta),
\qquad
\ell \equiv \log_{10} y,
\qquad
x = \log_{10} E \ \text{(normalised)} .
\label{eq:operator}
\end{equation}
Fixed-grid regression encourages the network to memorise bin indices whenever
narrow features shift with the parameters, as a relativistically smeared iron
line does. Training on randomly sampled subsets
of energy points instead forces genuine interpolation in energy, and the
emulator can then be evaluated on any grid without retraining, which makes it
instrument-independent across $0.1$--$100\,$keV. The network also embeds the
energy coordinate in random Fourier features \cite{tancik2020}, which counter
the tendency of multilayer perceptrons to learn sharp structure slowly or not
at all. It conditions on the parameters through FiLM layers \cite{perez2018}, in which
the parameters modulate intermediate activations instead of being concatenated
with them, and so capture interactions such as the joint dependence of the iron
line on inclination and spin. Its loss is the relative error in linear flux
rather than a mean squared error in log space, with a weak Sobolev
regulariser \cite{czarnecki2017} on the energy derivative to suppress
non-physical oscillations.

The final network consists of six residual FiLM-MLP blocks with about $8$ million
parameters. Of the held-out spectra, $85.2\%$ fall within $1\%$ mean relative error
and $99.99\%$ within $10\%$, with the largest residuals bracketing
$6.4\,$keV, where the reflection spectrum changes fastest. The speed-up over
the parent model is $4$--$10\times$, far short of the $200\times$ of
\textsc{rtfast}, although \textsc{rtfast2} scales considerably better under vectorised
evaluation \cite{ricketts2026}. The modular design trades raw throughput for
accuracy and grid-independence. The two emulators are also built on different underlying models:
\textsc{rtfast} targets \textsc{rtdist}, whereas \textsc{rtfast2} targets the
reflection component of a different \textsc{reltrans} variant.

Ricketts et al.\ further perform an ablation study, removing one component at a
time, which shows where the difficulty lies. The
fraction of held-out spectra within $1\%$ falls from $85.24\%$ to $76.94\%$
without FiLM conditioning and to $80.29\%$ without the Fourier embedding, while
removing the Sobolev regulariser or the trend head reduces it by less than one
percentage point, to $84.61\%$ and $85.01\%$ respectively
\cite{ricketts2026}.\footnote{Ricketts et al.\ also tabulate decrements of
$9.74$ and $5.81$ percentage points, which differ from the differences of the
tabulated yields; the yields are quoted here.} The main difficulty therefore
lies in representing strongly parameter-dependent localised structure rather
than the global trend, which is a power law. Capacity saturates as well: the same fraction rises from
$49.77\%$ at $16$K parameters to $75.47\%$ at $512$K and $85.24\%$ at $8$M, but
a $32$M network reaches only $85.02\%$, no better than the $8$M baseline.


%% file: section_trff.tex
\section{Emulating Relativistic Transfer Functions in Non-Kerr Spacetimes}
\label{sec:relxillnk}


The reverberation emulators of the previous section replace a model that is slow to evaluate. The emulator described in this section replaces a model whose multi-parameter table is too large to store. Adding a parameter to a table multiplies its size rather than adding to it, so two or three such additions can turn a table that fits easily in memory into one that is too large to load. This limit is reached well before the physics runs out of parameters worth fitting, and the case described below has already exceeded it. The work reported in this section removes the limit by replacing the table with a set of small neural networks, which occupy about two megabytes, four orders of magnitude less than the table they stand in for, and reproduce the tabulated quantity to a median $0.04\%$ of its peak.

\textsc{relxill\_nk} \cite{bambi2017,abdikamalov2019} extends the \textsc{relxill} reflection package \cite{dauser2013,garcia2014} to spacetimes that are not described by the Kerr metric, so that the Kerr hypothesis becomes a testable assumption rather than an input. The black hole is described by a
parametrically deformed metric, here the Johannsen metric \cite{johannsen2013}, in which deformation parameters ($\alpha_{13}$, $\alpha_{22}$, $\epsilon_3$, \dots) measure departures from Kerr and vanish when the Kerr solution is recovered.

\subsection{Tabulated Transfer Functions and Their Storage Limit}
\label{sec:nk:table}

The relativistic smearing of a narrow emission line is described by the Cunningham transfer function $f(g^\ast, r_{\rm e})$ \cite{cunningham1975}, which encodes how photons emitted at disc radius $r_{\rm e}$ are redistributed in energy by Doppler shifts, gravitational redshift and light bending. Writing
$g = E_{\rm obs}/E_{\rm em}$ for the redshift factor and
\begin{equation}
g^\ast = \frac{g - g_{\rm min}(r_{\rm e})}{g_{\rm max}(r_{\rm e}) - g_{\rm
min}(r_{\rm e})} \in [0,1]
\label{eq:gstar}
\end{equation}
for its value normalised to the redshift range accessible at that radius, the observed line profile is, schematically,
\begin{equation}
F_E(E) \;\propto\;
\int_{r_{\rm in}}^{r_{\rm out}} \mathrm{d}r_{\rm e}\;
\frac{r_{\rm e}\,\varepsilon(r_{\rm e})\, g^{3}}
     {\left(g_{\rm max} - g_{\rm min}\right)\sqrt{g^\ast\left(1-g^\ast\right)}}
\sum_{k=1,2} f_{k}(g^\ast, r_{\rm e}),
\label{eq:relline}
\end{equation}
where $\varepsilon(r_{\rm e})$ is the disc emissivity and the sum runs over the two branches $k$ into which the transfer function separates, corresponding to photons reaching the observer from the approaching and receding halves of the disc. The integrable $1/\sqrt{g^\ast(1-g^\ast)}$ divergence at the edges of each radial ring is the reason $g^\ast$, rather than $g$, is the natural
tabulation variable.

The ray-tracing calculation that produces $f_{k}$, together with $g_{\rm min}$, $g_{\rm max}$ and the cosine of the local emission angle $\cos\theta_{\rm e}$, is performed once and stored. Each table covers one deformation parameter at a time, sampled at $30$ values of spin $a$, $22$ of $\mu = \cos i$, $30$ of the deformation parameter, $100$ radii and $40$ values of $g^\ast$; the $\alpha_{13}$ table alone occupies $1.4\,$GB. Constraints derived from such a table are obtained with every other deformation parameter held at its Kerr value, which leaves open the possibility that the constraint is an artefact of that choice rather than a property of the data. Ruling out this possibility requires two deformation parameters to vary simultaneously. At the same resolution a joint $\alpha_{13}$--$\epsilon_{3}$ table would be $30$ times larger than the single-parameter table, approximately $40\,$GB, and would have to be regenerated from a correspondingly larger ray-tracing run and then held in memory by every fitting session. A third parameter would increase the size by another factor of $30$, to more than a terabyte. The table-based implementation therefore reaches its limit here: no such table has been built, and the obstacle is storage rather than any difficulty in the physics. The photon data behind the emulator's training set, which is the raw output of the ray-tracing runs over the $(a, \mu, \alpha_{13}, \epsilon_{3})$ grid, already amounts to about $200\,$GB.

\subsection{Three Networks with Physics-Informed Targets}
\label{sec:nk:nets}

The approach taken by Shashank et al. (in prep.) is to replace the table by three small multilayer perceptrons, one for each of the quantities required by Eq.~(\ref{eq:relline}):
\begin{itemize}
\item a \emph{transfer-function} network, mapping
      $(a, \mu, \alpha_{13}, \epsilon_3, r_{\rm e}, g^\ast)$ onto the two branches $f_{1}, f_{2}$;
\item an \emph{emission-angle} network with the same inputs, returning
      $\cos\theta_{\rm e}$ for both branches, which is needed whenever a non-isotropic limb law or an angle-dependent reflection spectrum is
      used;
\item a \emph{redshift-envelope} network, mapping
      $(a, \mu, \alpha_{13}, \epsilon_3, \ln r_{\rm e})$ onto
      $g_{\rm min}$ and $g_{\rm max}$, which closes
      Eq.~(\ref{eq:gstar}) and is required before the other two can be
      evaluated on a physical energy grid.
\end{itemize}
All three are fully connected networks with $\tanh$ activations, trained on samples drawn from the same ray-tracing code that generated the tables. The first two have roughly $2.4\times10^{5}$ parameters each and the third, whose target is a smooth one-dimensional function of radius, about $4.5\times10^{4}$.

Such small networks suffice because of the choice of training target, not because of the architecture. None of the three is trained on the physical quantity directly. Each target is first divided through by an analytic expression that captures its leading behaviour, so that what is left for the network to learn is a residual of order unity. The approach follows the same principle as the physics-informed losses of Sect.~\ref{sec:pinn_operators}, but applies it to the target rather than to the loss. In both cases the network is asked to learn only what the analytic description does not already supply. For the redshift envelope the reference is the weak-field limit of a circular Keplerian orbit,
\begin{equation}
g \;\simeq\; 1 - \frac{3}{2\,r_{\rm e}}
             \pm \sqrt{\frac{1-\mu^{2}}{r_{\rm e}}} ,
\label{eq:gasym}
\end{equation}
whose two signs correspond to $g_{\rm max}$ and $g_{\rm min}$; the network predicts the departure from Eq.~(\ref{eq:gasym}), which tends to zero at large radius by construction. The emission-angle target is normalised by the
Newtonian factor $\left(r_{\rm e}^{-1/2} - r_{\rm e}^{-3/2}\right)\sqrt{1-\mu^{2}}$ and offset by $\mu$, so that the network learns the light-bending correction to a flat-space geometry rather than the geometry itself. The transfer function is treated the same way, with a radius-dependent scale that is itself precomputed and distributed as a one-dimensional lookup table.

\subsection{Accuracy Against the Tabulated Model}
\label{sec:nk:accuracy}

\begin{figure}[t]
\centering
\includegraphics[width=\textwidth]{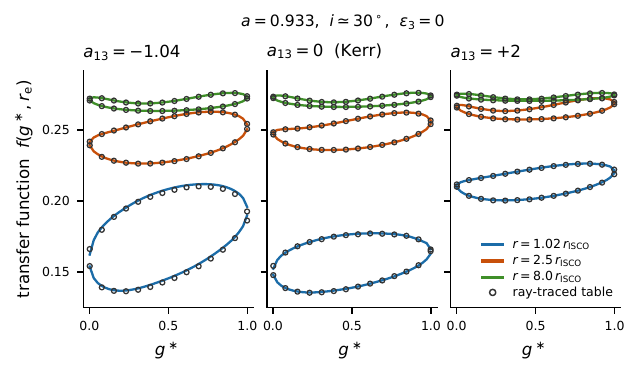}
\caption{Emulated relativistic transfer function (lines) against the ray-traced \textsc{relxill\_nk} table (circles), for a black hole of spin $a = 0.933$ with inclination $i \simeq 30^{\circ}$, and $\epsilon_{3} = 0$. The three panels show negative deformation ($\alpha_{13} = -1.04$), the Kerr case ($\alpha_{13} = 0$) and positive deformation ($\alpha_{13} = +2$), each at three radii.}
\label{fig:trffnn}
\end{figure}

Since the quantity being emulated has already been tabulated, validation is direct: the existing FITS table is the ground truth at every one of its grid points. Figure~\ref{fig:trffnn} compares the emulated transfer function with the tabulated one for a rapidly spinning black hole seen at intermediate inclination, for three values of the deformation parameter spanning the range over which the metric remains regular at that spin. Both branches are reproduced over the full $g^\ast$ range, including the edge behaviour that carries most of the weight in Eq.~(\ref{eq:relline}), and the deformed cases are reproduced as accurately as the Kerr one: the mean deviation over the radial grid is $0.10\%$, $0.04\%$ and $0.03\%$ of the peak transfer function for $\alpha_{13} = -1.04$, $0$ and $+2$ respectively.

Across $200$ randomly chosen grid points of the table, spanning the full range of spin, inclination and deformation and covering $1.4\times10^{6}$ individual transfer-function values at radii within $400\,r_{g}$, the mean absolute deviation is $0.04\%$ of the peak transfer function for the median parameter combination and $0.07\%$ at the $90$th percentile; the worst combination encountered reaches $0.45\%$. Individual points deviating by more than $1\%$ of the peak are rare and strongly localised: they account for $0.05\%$ of all points outside $2\,r_{g}$ but $7.6\%$ of those inside it, where the transfer function is small, the ray-tracing itself is least well sampled, and the contribution to the integrated profile is suppressed by the emissivity-weighted area element. These residuals lie one to two orders of magnitude below the few-per-cent cross-calibration uncertainties of the instruments the model is fitted to, which set the accuracy that such an emulator must reach.

The comparison carries two caveats. First, the tabulated model covers only one deformation parameter at a time, so a point-by-point check against it probes only the $\epsilon_{3} = 0$ slice of the emulator's domain; the second deformation parameter, which is the main motivation for building the emulator, can only be validated against fresh ray-tracing runs. Second, agreement at the level of the transfer function is a necessary but not a sufficient condition. An aggregate error budget can be met while a small systematic feature, too localised to move the mean deviation, still propagates into a biased posterior \cite{ricketts2026}. Verification at the level of the fitted parameters, by refitting simulated and archival spectra with both the tabulated and the emulated model, is the more demanding test and is in
progress.

\subsection{Deployment Inside the Fitting Package}
\label{sec:nk:deployment}

The emulator must run within the spectral-fitting package itself, here \textsc{xspec}, whose compiled model libraries cannot be assumed to include a machine-learning runtime. The networks are therefore exported as static arrays of weights and biases in C header files and compiled into the model library; a forward pass is a short sequence of dense matrix--vector products and $\tanh$ evaluations, with no external dependency and no file to download. Filling the coarse $100 \times 40$ grid in $(r_{\rm e}, g^\ast)$ from which the profile integral~(\ref{eq:relline}) is built requires of order $10^{4}$ forward passes per parameter combination, after which the existing interpolation onto the fine radial grid and the caching machinery of \textsc{relxill\_nk} are unchanged.

The shift in resource use is substantial. Around $5\times10^{5}$ float32 parameters in total, about two megabytes when compiled into the model library, replace the $\sim 40\,$GB two-parameter table that would otherwise be loaded into memory. The deformation parameters are also no longer interpolation variables. They enter the networks as real-valued inputs, so the model is evaluated at the requested value rather than interpolated between neighbouring table nodes. Treating them as continuous inputs removes the interpolation step, but it does not add information between the training samples. How accurately the network performs away from those samples must be tested separately with off-grid evaluations. Adding a further deformation parameter then requires one additional input neuron and a training set that covers the new direction, rather than another factor of $30$ in stored table size.

Nothing in this argument is specific to metric deformations. The same reasoning applies to any extension that adds a parameter to a tabulated model, and the two deformation parameters used here are a concrete case in which the table has already become too large to load in a fitting session. Work is ongoing on the end-to-end validation described above and on extending the same treatment to the remaining deformation parameters and metrics supported by \textsc{relxill\_nk}.

%% file: section_wind.tex
\section{Emulating Disc-Wind Radiative Transfer: \textsc{xrade}}
\label{sec:discwind}

The \textsc{rtfast} emulators address a model that is expensive because it
is evaluated often. The X-ray Accretion Disc-wind
Emulator (\textsc{xrade}) \cite{matzeu2022} addresses a model
that is expensive because a single evaluation takes hours, and the difference
in cost structure changes almost every design decision. The physical target
differs too. Instead of reprocessing in a bound disc, the model describes an
accretion disc wind, a fast ionised outflow whose absorption and emission
features overlap the Fe~K band. The model parameters are normalised to Eddington and
gravitational units, so the predicted spectra are invariant under black hole mass
and the emulator applies across the mass scale.

\subsection{The Simulator and Its Cost}
\label{sec:dw:simulator}

The underlying calculation is the 2.5D Monte Carlo radiative transfer
(\textsc{mcrt}) code of Sim et al. \cite{sim2008,sim2010}, which propagates
photon packets through a bi-conical, axisymmetric wind. IThe code is expensive
because of the physics it includes: the local ionisation state and velocity field are
computed self-consistently throughout the flow rather than assumed, so
absorption and emission are treated together and the ionisation is stratified
along and across the wind, with special relativistic Doppler shifts and
aberration between the comoving frame and the observer frame \cite{matzeu2022}.
Iron charge states from Fe\,\textsc{x} to Fe\,\textsc{xxvi} are covered,
together with K-shell transitions in lighter elements. Each simulation
propagates $160{,}000$ photon packets, a number set by requiring the residual
Monte Carlo noise to remain below $3\%$, which therefore sets the accuracy the
emulator must reach.

Matzeu et al. generated two tables, \textsc{fast32} and \textsc{slow64},
named for wind launch radii of $R_{\rm min} = 32\,r_{g}$ and $64\,r_{g}$ and
tuned to the fastest observed outflows and to slower outflows, respectively. Each holds
$86{,}400$ spectra, $172{,}800$ in total, and generating them took
approximately eight months on $600$ cores. Per spectrum the cost is $10$--$50$
minutes at CCD resolution and $2$--$3$ hours at the $2\,$eV resolution of a
microcalorimeter \cite{matzeu2022}. At those rates the model cannot be
evaluated inside a likelihood, and even building a table fine enough to
interpolate takes months.

\subsection{Training Set and Architecture}
\label{sec:dw:training}

The emulator maps six inputs onto $1000$ logarithmically spaced energy bins
over $0.1$--$511\,$keV: the photon index $\Gamma$, the normalised mass outflow
rate $\dot{M}_{\rm w}$, the terminal-velocity scaling $f_{\rm v}$,
the ionising luminosity $L_{\rm X}$ in Eddington units, the observer angle
$\mu = \cos\theta$, and the launch radius $R_{\rm min}$, which enters as a
binary switch between the two tables. The training set is the \textsc{mcrt} grid
itself, split $80/10/10$ into training, validation and test sets
\cite{matzeu2022}.

Training on a regular grid is the decision that most distinguishes
\textsc{xrade} from the \textsc{rtfast} emulators, which draw quasi-random
samples from the prior volume. The grid was not a free choice: the grid already
existed, and at $10$--$50$ minutes per spectrum a bespoke space-filling design
would have meant a second eight-month run. Matzeu et al. describe the regular grid as a limitation
rather than a preference: random sampling would cover the domain better, just as
random search outperforms grid search in hyper-parameter optimisation
\cite{bergstra2012}. They identify the logarithmic spacing of $\dot{M}_{\rm
w}$ and $L_{\rm X}$ as a probable source of the largest errors, because it
samples the high outflow-rate region sparsely, and suggest regenerating the grid with linear spacing in those
two parameters \cite{matzeu2022}. A training set inherited
from a pre-existing grid constrains the achievable accuracy in ways that no
architectural change repairs.

The network is a standard fully connected network with three dense layers of
$1000$ neurons and $2{,}009{,}000$ trainable parameters \cite{matzeu2022}. Its
activation and its loss both follow from the physics of the output. A
rectified linear unit outperformed $\tanh$, sigmoid, exponential linear unit
and linear activations, and also the activation functions that Alsing et al.\ \cite{alsing2020}
designed for spectral emulation. With this activation the outputs are
guaranteed to be non-negative, as a physical spectrum requires, but the network
cannot be trained on logarithmic spectra, which take negative values. The loss is a mean squared error in
linear flux, chosen because its sensitivity to outliers is useful here: the
narrow absorption and emission lines are the outliers, and a loss that
tolerated them would smooth out the very features the model is designed to predict.
The network was trained for $1500$ epochs with the Adam optimiser
\cite{kingma2014}; the batch size was increased every $500$ epochs, from $1$ to
$100$ and then to $1000$, which is equivalent to decaying the learning rate
\cite{smith2017}.

\subsection{Validating Off the Grid}
\label{sec:dw:validation}

Since the training set is a grid, the held-out split consists of grid points
too, so the held-out set tests only whether the network has memorised the grid.
Whether the network has learned the underlying function is instead tested with
$2000$ new \textsc{mcrt} simulations with
parameters drawn uniformly across the domain, compared with the emulator's
predictions through the fractional error $|\hat{y} - y|/y$ \cite{matzeu2022}.

For most of the sample the fractional error falls below the noise floor of the
simulations themselves, with no bias in any individual parameter and typical
errors at the per-cent level. The exception is the $7$--$8\,$keV band, where
Fe\,\textsc{xxv} and Fe\,\textsc{xxvi} appear in both emission and absorption;
smaller excesses appear at O\,\textsc{viii}, Ne\,\textsc{x} and
Si\,\textsc{xiv}. Matzeu et al.\ also propagated the residuals into parameter space,
which an aggregate error budget cannot do. When emulated spectra at the $70$th
to $90$th percentiles of $8\,$keV fractional error are folded through the
\emph{XMM-Newton} EPIC-pn response and fitted with the original \textsc{mcrt}
tables, the fits recover the parameters well except for the observer angle
$\mu$, which controls the shape of the wind features most strongly
\cite{matzeu2022}.

\begin{figure}[t]
\centering
\includegraphics[width=0.9\textwidth]{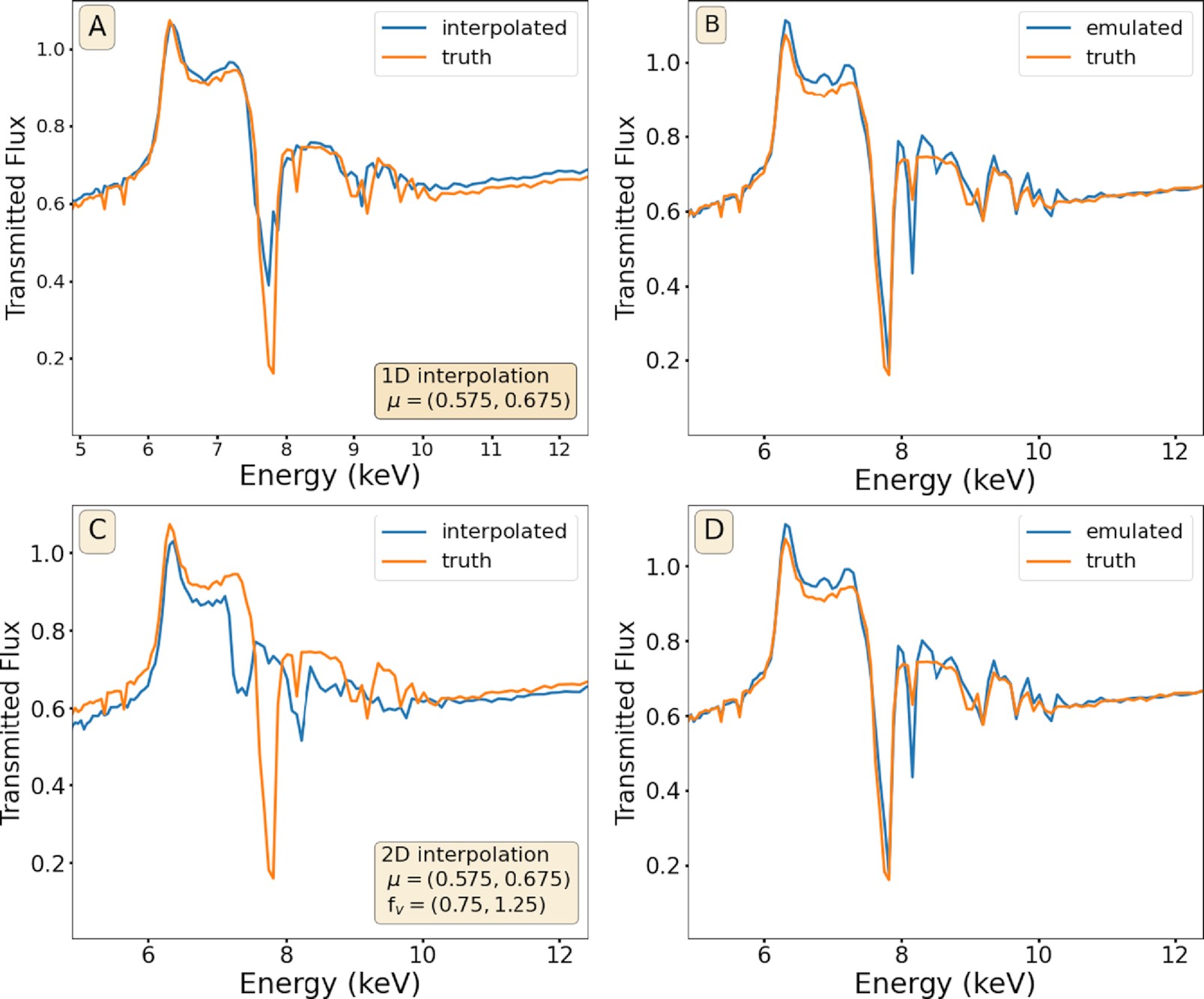}
\caption{Interpolation versus emulation for the disc-wind model. Panels A and C show linear interpolation (blue) compared with the simulated spectrum (orange);
panels B and D show the \textsc{xrade} prediction (blue) compared with the same
simulated spectrum. In the top row only $\mu$ is interpolated, between the grid values
$0.575$ and $0.675$; in the bottom row $\mu$ and $f_{\rm v}$ are interpolated
together, $f_{\rm v}$ between $0.75$ and $1.25$. Interpolating one parameter
already makes the absorption trough near $8\,$keV too shallow, and
interpolating two loses it altogether, while the emulator reproduces the simulated spectrum in
both cases. Adapted from MNRAS 515, 6172–6190 (2022) \cite{matzeu2022}.}
\label{fig:xrade-interp}
\end{figure}

Figure~\ref{fig:xrade-interp} compares the emulator directly with linear
interpolation.
With one free parameter, linear interpolation between adjacent $\mu$ grid
points reproduces the simulated spectrum reasonably well, although the
absorption trough is too shallow. When both $\mu$ and $f_{\rm v}$ are varied,
linear interpolation fails completely, because the two parameters shift the
feature in energy and change its depth at the same time, and interpolation
can follow neither. The emulator reproduces the simulated spectrum in both
cases \cite{matzeu2022}. This example shows where the general
argument for emulation applies: interpolation breaks down where
parameters act on a feature's position and amplitude at once.

On the combined \emph{XMM-Newton} and \emph{NuSTAR} spectra of the quasar
PDS~456, which shows the best-established P-Cygni profile of any accretion
disc wind, the emulator and the original table give equally good fits, with
parameter discrepancies below $10\%$. Nested sampling with \textsc{bxa}
\cite{buchner2014} driving \textsc{MultiNest} \cite{feroz2009} recovers
consistent posteriors from both \cite{matzeu2022}. Agreement at the level of
posteriors is the appropriate test for an emulator.

\subsection{Speed-Up and Deployment}
\label{sec:dw:deployment}

The emulator costs $4.9 \times 10^{-5}\,$s of CPU time per spectrum, compared
with $10$--$50$ minutes for the simulator. A total of $533{,}520$ spectra were
emulated in minutes, whereas the original $172{,}800$ simulated spectra
required eight months on $600$ cores.\footnote{Matzeu et al.\ quote both
$\sim\!4\,$s and about four minutes for this batch; their per-spectrum rate
implies $\sim\!26\,$s.} The reported accuracy is an ``average mean squared
error'' of $1.4\%$ (a fractional rather than a squared quantity, despite the
name), and the error remains within $10\%$ across the band
\cite{matzeu2022}.

Rather than placing the network inside the likelihood, Matzeu et al. use it to
generate finer tables for standard fitting packages, which leaves existing
workflows intact. They note that a finer table is still an interpolated table,
and state direct integration into Bayesian likelihood evaluation as the goal
\cite{matzeu2022}. The launch radius $R_{\rm min}$ remains a binary switch rather than a fitted
parameter, so the quantity controlling the inferred wind energetics cannot be
measured; making it continuous would require new simulations rather than a new
network. \emph{XRISM} has already resolved wind features that CCD spectra could only
blend, and NewAthena will provide even higher resolution. Both missions make a
self-consistent wind model more valuable and more expensive to compute
\cite{matzeu2022}.